\pdfoutput=1
\RequirePackage{fix-cm}
\documentclass[aps,prl,reprint,superscriptaddress,amsmath,amssymb,floatfix,nofootinbib]{revtex4-2}
\usepackage[T1]{fontenc}
\usepackage{amsmath,amssymb}
\usepackage{newtxtext,newtxmath}
\usepackage{graphicx}
\usepackage{xcolor}
\usepackage[english]{babel}
\usepackage{microtype}
\definecolor{link}{HTML}{000080}
\usepackage[colorlinks=true,allcolors=link,pdfauthor={Hanlin Chen, Zhiyuan Lu, Guosheng Xu}]{hyperref}
\newcommand{\act}{\mathcal A}
\newcommand{\res}{\mathcal R}
\newcommand{\uw}{\,\mu\mathrm{Wb}}
\newcommand{\mw}{\,\mathrm{mWb}}
\newcommand{\bp}{B_\phi}
\newcommand{\gap}{\Delta_X}
\newcommand{\papername}{Opening Closed Magnetic Transport Channels via Saddle-Orbit Action}
\newcommand{\linkdoi}[2]{\href{https://doi.org/#1}{#2}}
\newcommand{\ccflux}{\Phi_{CC}}
\newcommand{\hhflux}{\Phi_{HH}}
\newcommand{\wflux}{\Phi_{\mathrm w}}

\usepackage{booktabs}
\hypersetup{pdftitle={\papername}}
\begin{document}
\pdfbookmark[0]{Main Letter}{letter}
\title{\papername}
\author{Hanlin Chen}
\affiliation{Institute of Plasma Physics, Hefei Institutes of Physical Science, Chinese Academy of Sciences, Hefei 230031, China}
\affiliation{University of Science and Technology of China, Hefei 230026, China}

\author{Zhiyuan Lu}
\email[First corresponding author, ]{zhiyuan.lu@ipp.ac.cn}
\affiliation{Stellar Fusion Energy Technology Co., Ltd., Hefei 230088, China}

\author{Guosheng Xu}
\email[Second corresponding author, ]{gsxu@ipp.ac.cn}
\affiliation{Institute of Plasma Physics, Hefei Institutes of Physical Science, Chinese Academy of Sciences, Hefei 230031, China}

\begin{abstract}
Magnetic islands matching flux and local orbit stability can wire into different transport networks, yet a closed path gives zero flux and gradient, stalling design. For a class of exact symplectic field-line maps, the magnetic action difference between two saddle orbits equals the imbalance of first-exit flux reflected at opposite ends of an island strip, giving a differentiable lower bound even under manifold splitting. In 3D Wendelstein 7-X fields, this two-orbit invariant steers coil currents across the dead zone to open a prescribed channel and gauge the switching margin.
\end{abstract}
\maketitle

\onecolumngrid
\noindent\begin{minipage}{\linewidth}
\makeatletter\def\@captype{figure}\makeatother
\centering
\includegraphics[width=.93\linewidth]{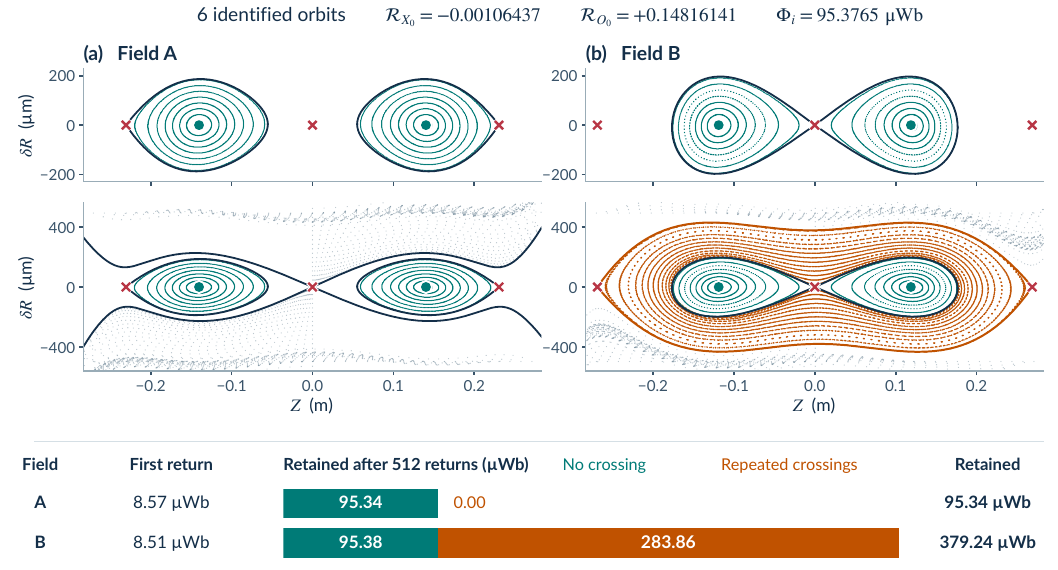}
\caption{\label{pair}Matched islands, different paths. Two W7-X vacuum fields at the $5/4$ resonance. Top, island interiors with centers (dots) and saddles (crosses). The principal center lies off scale. Middle, exterior launches added. Gray lines leave the window. Orange lines stay for 512 returns and change sides at least twice. Curves trace invariant manifolds. Bottom, fluxes from a separate grid at $Z>0$. One return spans four field periods.}
\end{minipage}
\par\vspace{6pt}
\twocolumngrid

Controlling field-line connectivity across resonant magnetic islands is central to 3D magnetic confinement---from stellarator island divertors guiding exhaust toward targets \cite{feng} to resonant perturbations at tokamak edges---and exemplifies transport control in Hamiltonian systems \cite{meiss}. Standard magnetic design shapes islands through local invariants: enclosed flux (or width) alongside Greene's residue, a measure of linearized periodic-orbit stability \cite{greene,cary,geraldini,smietopt}.

Local island invariants, however, do not fix global transport topology. Multiple island chains can coexist at a single resonance in Wendelstein 7-X (W7-X) \cite{davies,davies2}, and separatrix reconnection rearranges transport pathways in Hamiltonian maps \cite{howard,mugnaine}, DIII-D \cite{bardoczi}, and Heliotron J \cite{cai}. This leaves inverse design with two blind spots: a field constrained only by island flux and residue may sit arbitrarily close to a connectivity transition, and---more fundamentally---whenever a target channel is closed, its flux vanishes over a finite parameter neighborhood, starving gradient optimization of directional signal.

Here we show that two saddle periodic orbits resolve both blind spots. Their magnetic action difference equals the imbalance of flux reflected at opposite ends of an island strip, supplying a smooth lower bound on open-channel flux, a first-order switching margin, and an analytic coil gradient that guides a 3D W7-X field across the zero-flux plateau to open a prescribed path.

\begin{figure*}[t]
\centering
\includegraphics[width=.92\textwidth]{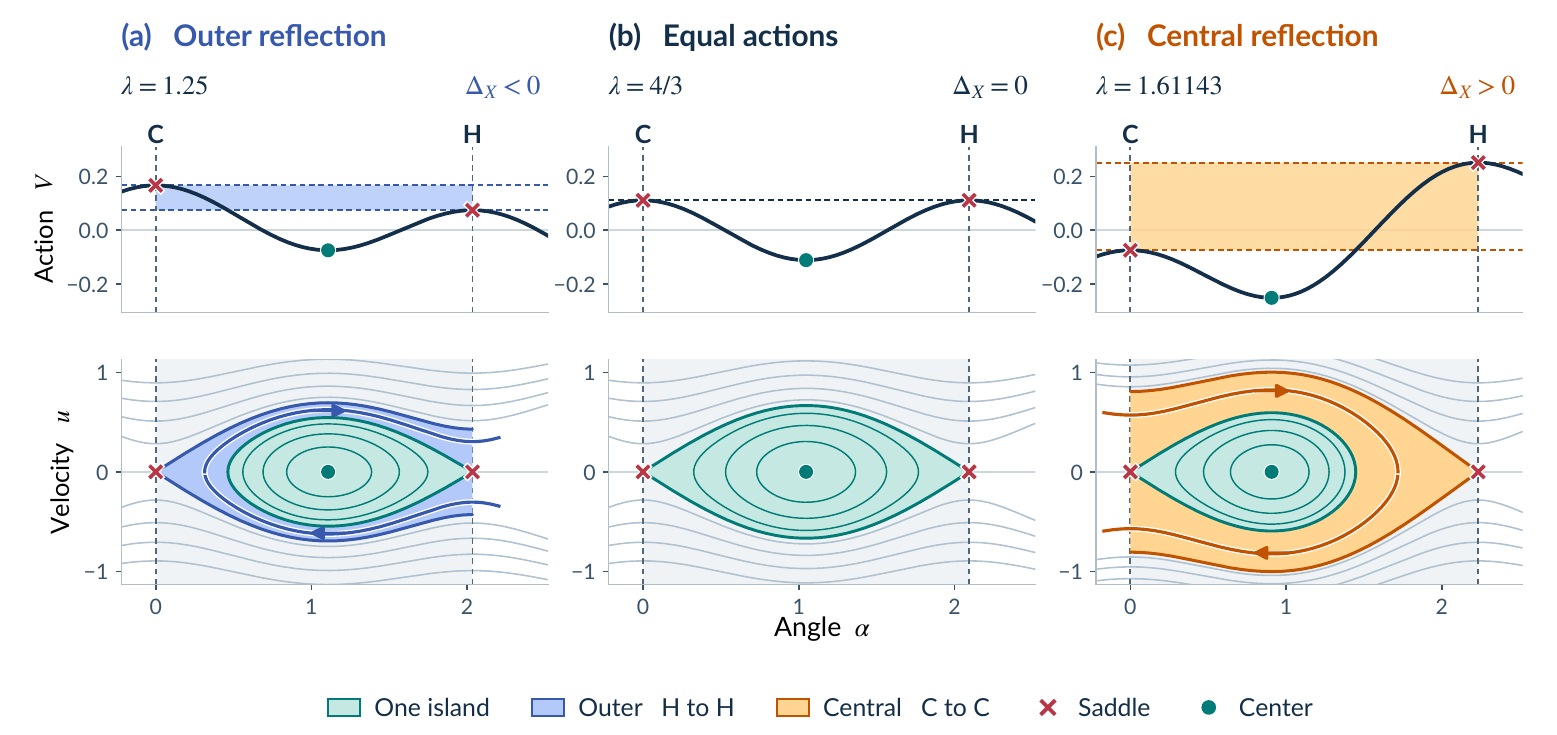}
\caption{\label{model}Two routes around one island. Top, action $V(\alpha)$ of constant paths. The shaded band spans the two saddle levels. Bottom, contours of $E=u^2/2+V(\alpha)$, with a representative trajectory (arrows). (a) Entry and exit through the outer end H. (b) Equal levels eliminate both reflections in this integrable model. (c) Entry and exit through the central end C. Teal islands in (a) and (c) have equal areas.}
\end{figure*}

\emph{Matched islands, different paths.}---As a controlled benchmark in a real coil geometry, consider two W7-X vacuum fields at the $5/4$ resonance (Fig.~\ref{pair}). Fixing both principal residues and circuit-group current sums, we match the flux inside each submillimeter secondary island ($95\uw$). Even outside, nearly the same flux crosses right to left on the first return.

The difference emerges afterward. In A, every sampled line that changes sides leaves the window within 512 returns, retaining $95\uw$. In B, a $284\uw$ layer stays and crosses at least twice, raising retained flux to $379\uw$---nearly four times A. Starting from A, two periodic field lines already measure the competing routes before a path opens.

\emph{Which way does a field line turn?}---Follow a line forward along $\mathbf B$ into the strip around the right island of Fig.~\ref{pair}, bounded by cuts through saddles $X_0$ at the central gap C and $X_+$ at the exterior H, until its first exit.

Lines entering and leaving through C turn back toward the neighboring island; those through H turn back to the exterior. These reflections carry incident fluxes $\ccflux$ and $\hhflux$ per return: relative to this strip, reflection at C enters the central channel between islands in Fig.~\ref{pair} rather than escaping to H. Crossings contribute to neither, and a returning line may escape later.

Each saddle represents a periodic field line. Its magnetic action is $\act(X)=\oint_X\mathbf A\cdot d\mathbf X$, with $\mathbf B=\nabla\times\mathbf A$ \cite{carylj}. The two lines have the same winding and bound an oriented ribbon $\Sigma$ in the symmetry quotient. Stokes' theorem gives
\begin{equation}
 \gap\equiv\act(X_+)-\act(X_0)=\int_\Sigma\mathbf B\cdot d\mathbf S .
 \label{gap}
\end{equation}
This signed flux stays smooth even when the channel is closed. What does its sign tell us?

Center--saddle action differences estimate island width \cite{momo}; Fig.~\ref{model} shows why comparing two \emph{saddles} answers a different question. In this integrable model, the two maxima act as barriers. A trajectory with energy between them clears only the lower barrier and turns back, with incident area per unit time equal to the level gap [Supplemental Material (SM)~\cite{SM}, Sec.~II]. In Fig.~\ref{model}(a) only the exterior admits such trajectories; as the levels cross, the band closes and reopens at C, giving equal-area islands approached from opposite sides in (a) and (c).

Equal saddle actions also mark separatrix reconnection in certain nontwist maps \cite{petrisor,wurm}. What survives in a nonintegrable field where lines can turn back at \emph{both} ends?

\begin{figure*}[t]
\centering
\includegraphics[width=\textwidth]{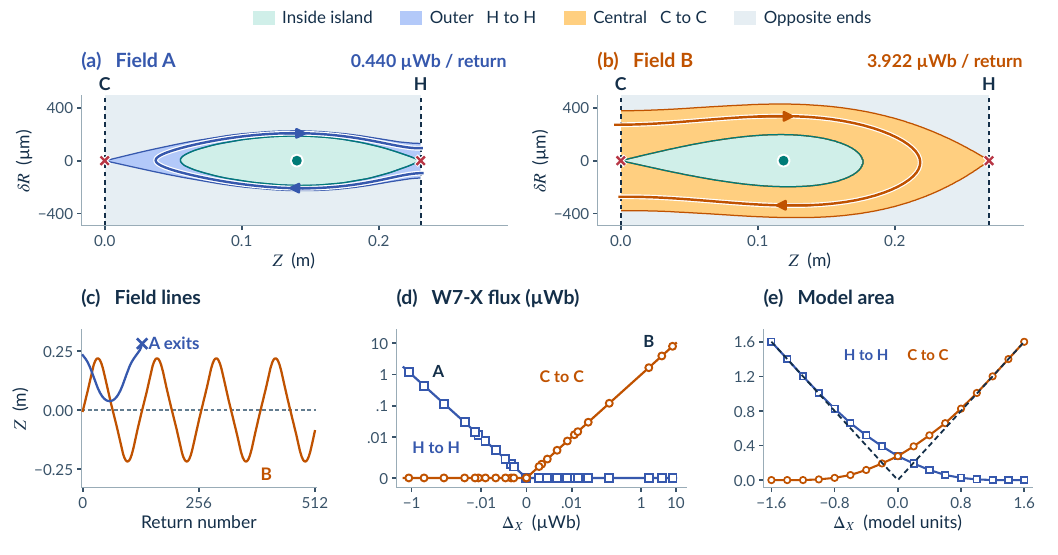}
\caption{\label{paths}First exits. (a),(b) W7-X points classified by entrance and first exit. Arrows follow one line per field. (c) The same lines in the full window. (d) Reflected flux per return in 25 W7-X fields and lower bounds $[-\gap]_+$ (blue) and $[\gap]_+$ (orange), with $[x]_+=\max(x,0)$, on nonlinear axes. (e) Perturbed standard map: independently sampled areas per iterate (symbols) and nonzero lower bounds (dashed).}
\end{figure*}

\emph{What two orbits determine.}---MacKay, Meiss, and Percival linked action differences to transport across cantori and between resonances \cite{mackay,resonances}, and Yeates and Hornig obtained the net flux across a partial barrier from its bounding hyperbolic orbits \cite{yeates}. Here each reflection carries zero net flux through its entrance, so we count turns.

Let $F$ advance a field line by one return with action $S$, and restrict $\eta=\mathbf A\cdot d\mathbf X$ to the section; endpoint variation gives \cite{meiss}
\begin{equation}
 F^*\eta-\eta=dS .
 \label{pull}
\end{equation}
Join the two saddles by the arc $\ell$ of points that return to their initial height $Z$. Integrating Eq.~(\ref{pull}) along $\ell$ identifies $\gap$ with the signed flux between $\ell$ and its image.

The arc separates upward from downward motion on the next step, and its image does so for the preceding step; between them a field line reverses in $Z$. For positive twist (final height increasing with initial radius at fixed initial height) and $B_\phi>0$, maxima count positively and minima negatively.

Over a complete passage, maxima and minima alternate: lines returning to C have one extra maximum, those returning to H one extra minimum, and crossings cancel in pairs. Flux preservation weights every turn equally, giving
\begin{equation}
 \boxed{\gap=\ccflux-\hhflux .}
 \label{balance}
\end{equation}
Two periodic orbits thus encode the imbalance between entire classes of trajectories, provided a single positive-twist branch covers all turns with complete accounting of entries and exits at both ends; trapped invariant sets cancel (SM, Sec.~I).

\emph{When both ends reflect.}---Equal actions imply equal reflected fluxes. Must both vanish? Manifold splitting can generate additional lobes \cite{turnstile}. In the perturbed standard map of Fig.~\ref{paths}(e), both ends reflect a finite area at equal actions. Balance alone cannot locate the opening; in nonintegrable 3D fields, a reliable constraint must be a lower bound, not an equality.

In the W7-X filament model \cite{simsopt}, we varied coil currents at fixed principal residues and group current sums, choosing A and B on opposite sides of the island-flux maximum; their radial widths differ (SM, Secs.~III--V). Across the scan we resolve at most one reflection type per field; where one end reflects, $\operatorname{sgn}\gap$ identifies it and $|\gap|$ gives its flux [Fig.~\ref{paths}(d)].

\begin{figure*}[t]
\centering
\includegraphics[width=.90\textwidth]{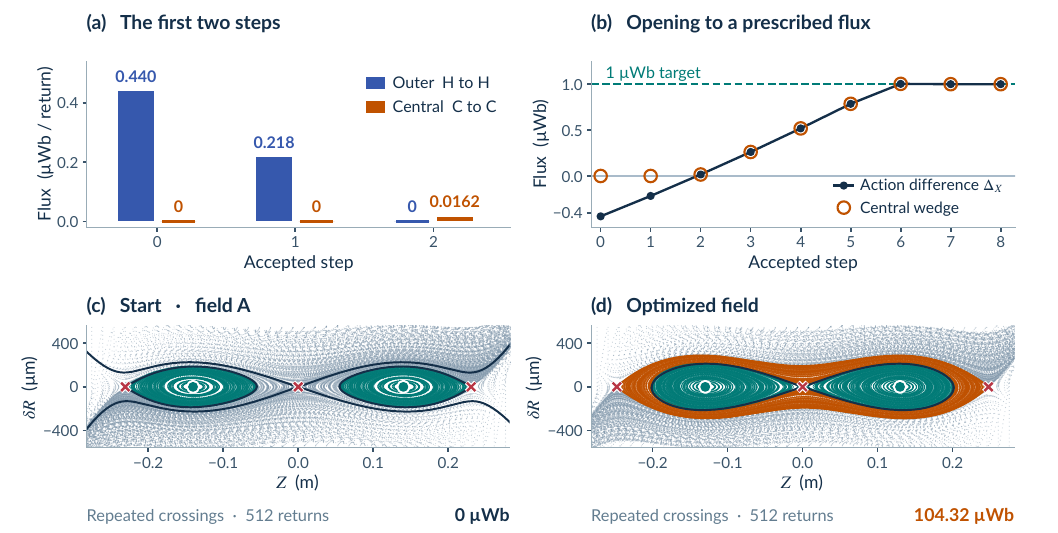}
\caption{\label{control}Opening the central channel from A. (a) First-exit fluxes at the start and after the first two steps. (b) Signed action difference used by the optimizer and independent integrals of the central crossing wedge. (c),(d) The same launches before and after optimization, with colors and retention test as in Fig.~\ref{pair}. The optimized field differs from B.}
\end{figure*}

Independent first-exit counts confirm the switch [Fig.~\ref{paths}(a),(b)]: A reflects $0.44\uw$ per return at the outer end, and B reflects $3.92\uw$ at the central end. Sampled reflections in A escape, whereas those in B stay [Fig.~\ref{paths}(c)].

Why does $3.92\uw$ per return yield a $284\uw$ layer? Multiplying entry flux by the flux-weighted mean stay of about 72 returns gives the occupied flux in B \cite{exit}, matching direct counts of repeatedly crossing lines; in A it is transient. Persistence requires a separate test (SM, Secs.~IV and V).

\emph{Designing a path before it opens.}---Choose a minimum flux $\Phi_*>0$ to return through C. Since $\hhflux\geq0$, Eq.~(\ref{balance}) gives
\begin{equation}
 \boxed{\gap\geq\Phi_* \quad\Longrightarrow\quad \ccflux\geq\Phi_* .}
 \label{design}
\end{equation}
For the outer end, replace $\gap$ by $-\gap$. This bound differs from a prediction: at $\gap=0$ in Fig.~\ref{paths}(e) it vanishes even though both routes carry flux, so enforcing it can exclude feasible fields; still, it guarantees a minimum without tracing trajectories.

Start from A, without using B or the scan direction, and prescribe $1\uw$ per return at C, holding both principal residues and current-group sums fixed while letting island flux vary. Under the small perturbations tested, the one-way midplane flux stays zero, stalling direct gradient optimization (SM, Sec.~VI).

The outer route, however, already carries flux. Wherever $\ccflux$ vanishes locally in current space, Eq.~(\ref{balance}) gives
\[
 \nabla_{\mathbf I}\gap=-\nabla_{\mathbf I}\hhflux .
\]
Reducing outer reflection brings the two routes closer to balance. Since action is stationary on a periodic orbit, only the vector-potential change along the two orbits enters, yielding an analytic coil gradient (SM, Sec.~I).

Viewed through the target channel alone, step 1 looks idle: its flux stays zero while outer reflection drops from $0.440$ to $0.218\uw$ per return [Fig.~\ref{control}(a)]. Step 2 opens the central channel ($0.0162\uw$ per return), and eight accepted steps reach $1\uw$ per return. Independent integration confirms $1\uw$ each way across the midplane, with zero net transfer to this precision [Fig.~\ref{control}(b)], for a $0.266\%$ current-norm change ($8.09\,\mathrm{kA\cdot turn}$). The circulating layer carries $104\uw$ on one side, and island flux grows from $95$ to $118\uw$ [Fig.~\ref{control}(c),(d)].

The same projected gradient gauges how close a field sits to switching. Dividing $|\gap|$ by the norm of $\nabla_{\mathbf I}\gap$ projected onto the fixed-residue, fixed-sum subspace gives the smallest first-order current shift to $\gap=0$: $2.85\,\mathrm{kA\cdot turn}$ ($0.09\%$ of $\|\mathbf I_{\mathrm A}\|_2$) at A, $0.095\,\mathrm{kA\cdot turn}$ right after opening at step 2, and $4.97\,\mathrm{kA\cdot turn}$ ($0.16\%$) at the endpoint (SM, Sec.~VI). Widening $|\gap|$ via Eq.~(\ref{design}) deliberately pushes the field away from $\gap=0$.

More broadly, for exact symplectic maps satisfying these twist and passage conditions, two periodic orbits bound the flux of an entire first-exit trajectory class---even where net entrance flux vanishes and homoclinic splitting breaks integrability. While our W7-X benchmark intentionally isolates pure connectivity switching on submillimeter vacuum secondary islands at fixed principal residues, the same stationary-action gradient applies directly to macroscopic divertor islands and perturbed tokamak edges, where it can be coupled with free-boundary plasma response, engineering coil tolerances, and target-intersecting transport models. Where bounding saddle orbits persist and respond to external controls, a transport path becomes a differentiable design target before it exists.

\begin{acknowledgments}
\emph{Acknowledgments.}---%
This work was supported by the National Magnetic Confinement Fusion Energy Program of China (Grant No.~2025YFE03110000), the National Natural Science Foundation of China (Grant No.~12405274), the Anhui Provincial Key Research and Development Project (Grant No.~2023a05020008), and the Strategic Priority Research Program of the Chinese Academy of Sciences (Grant No.~XDB0790302). The authors are particularly grateful to Stellar Fusion Energy Technology Co., Ltd. for its substantial support of this work, which is one of the research outcomes of a collaborative project conducted under a contract signed between the company and the Hefei Institutes of Physical Science, Chinese Academy of Sciences.\newline The authors declare no conflicts of interest.
\end{acknowledgments}

\clearpage
\onecolumngrid
\fontsize{10}{11.5}\selectfont
\pdfbookmark[0]{Supplemental Material}{supplement}
\begin{center}
\textbf{\large Supplemental Material for\\[2pt]\papername}\\[6pt]
Hanlin Chen,$^{1,\,2}$ Zhiyuan Lu,$^{3,\,*}$ and Guosheng Xu$^{1,\,\dagger}$\\[4pt]
{\small\itshape
$^1$Institute of Plasma Physics, Hefei Institutes of Physical Science, Chinese Academy of Sciences, Hefei 230031, China\\
$^2$University of Science and Technology of China, Hefei 230026, China\\
$^3$Stellar Fusion Energy Technology Co., Ltd., Hefei 230088, China}
\end{center}
\vspace{4pt}
\makeatletter
\@booleantrue\secnumbers@sw
\makeatother
\setcounter{section}{0}
\setcounter{subsection}{0}
\setcounter{equation}{0}
\setcounter{figure}{0}
\setcounter{table}{0}
\setcounter{page}{1}
\renewcommand{\thepage}{S\arabic{page}}
\renewcommand{\theequation}{S\arabic{equation}}
\renewcommand{\thefigure}{S\arabic{figure}}
\renewcommand{\thetable}{S\arabic{table}}
\renewcommand{\theHsection}{S.\arabic{section}}
\renewcommand{\theHsubsection}{S.\arabic{section}.\arabic{subsection}}
\renewcommand{\theHequation}{S\arabic{equation}}
\renewcommand{\theHfigure}{S\arabic{figure}}
\renewcommand{\theHtable}{S\arabic{table}}
\renewcommand{\arraystretch}{1.12}
\raggedbottom
\setcounter{secnumdepth}{1}
\setlength{\tabcolsep}{5pt}
\setlength{\abovedisplayskip}{5pt minus 1.5pt}
\setlength{\belowdisplayskip}{5pt minus 1.5pt}
\setlength{\abovedisplayshortskip}{3pt}
\setlength{\belowdisplayshortskip}{4pt}

\section{The signed flux between saddles}

Let $F$ advance a field line by $T$ and identify the sections by symmetry. For a smooth field with $\bp>0$, $d(R,Z)/d\phi=R(B_R,B_Z)/\bp$. The section one-form $\eta$ induced by $\mathbf A\cdot d\mathbf X$ satisfies $d\eta=-\bp\,dR\wedge dZ$. Locally choose $\eta=P(R,Z)dZ$, with $P_R=-\bp$. The invariant measure is $d\nu=\bp\,dR\,dZ$.

Write $S(z)$ for the integral of $\mathbf A\cdot d\mathbf X$ along a field line from $z$ to $Fz$. The interior variation of this integral vanishes because $\mathbf X'\parallel\mathbf B$. Identifying the sections in a common symmetry-compatible gauge leaves the endpoint terms $dS=F^*\eta-\eta$. A gauge change adds an endpoint difference to $S$ and cancels on a periodic orbit. The saddles have equal winding, so a common circulation offset also cancels in their action difference. For any oriented arc $\ell$ from $X_0$ to $X_+$, $\int_{F\ell}\eta-\int_\ell\eta=\gap$. This is the classical signed-area identity (MacKay, Meiss, and Percival, Refs.~18 and 19 of the Letter). Their resonance transition areas involve heteroclinic orbits. Yeates and Hornig (Ref.~20, Theorem~1) use a partial barrier of invariant-manifold segments. Here the equal-height arc need not follow either manifold. Its role is to distinguish signs of successive steps. A connecting arc mapped onto itself would require $\gap=0$.

For $G=M_{21}\ne0$, $M=DF$ in $(R,Z)$ order, endpoint heights $q,Q$ locally determine the initial and final radii $r(q,Q),s(q,Q)$. At $Q=q$ close the path radially. The closure contributes zero action in this gauge. Let $\act(q)$ denote the action of the radially closed path. Endpoint variation gives
\begin{equation}
 D(q)=s(q,q)-r(q,q),\qquad
 \act'(q)=P(s,q)-P(r,q)=-\int_{r(q,q)}^{s(q,q)} B_\phi(R,q)\,dR .
\end{equation}

Here $P(r,q)$ and $P(s,q)$ are evaluated at $r=r(q,q)$ and $s=s(q,q)$. Write $c=Z(X_0)$ and $h=Z(X_+)$. The section arc in the Letter is $\ell=\{(r(q,q),q):c\le q\le h\}$. Its image consists of the points $(s(q,q),q)$. We take the oriented boundary of the ribbon in three dimensions to be $X_+-X_0$.

\subsection{Counting passages through the strip}
On a positive-twist branch, $\partial_Q r>0$ and $\partial_q s<0$ at fixed opposite endpoint height. Thus $R>r(q,q)$ means that the next step increases the height, and $R>s(q,q)$ means that the preceding step increased it. Let $\sigma^+(z)=\mathbf1_{\{Z(Fz)>Z(z)\}}$ and $\sigma^-(z)=\sigma^+(F^{-1}z)$. The difference is supported between the two arcs. Integrating first in $R$ and then from $c$ to $h$ gives
\begin{equation}
 \int_{\Omega}(\sigma^- -\sigma^+)\,d\nu
 =\int_c^h dq\int_{s(q,q)}^{r(q,q)}\bp\,dR
 =\act(h)-\act(c)=\gap .
 \label{turn}
\end{equation}
Here $\Omega$ is the section region between the two cuts on the selected branch. It must contain the full turning region with no additional uncounted turns. Contacts with the cuts and tangencies of zero measure can be discarded. A step jumping across both cuts has no interior iterate and contributes no reflection. We define entries by the first interior iterate, so no continuous-time crossings between sections are inferred.

Assume that apart from invariant sets of finite measure, almost every visit contributing to Eq.~(\ref{turn}) belongs to a finite passage entering and leaving at C or H. Let $E_{ij}$ consist of first interior points for entry at $i$ and first exit at $j$, and let $N(z)$ count consecutive interior points from entry to the last point before exit. Set $\Phi_{ij}=\nu(E_{ij})$. The sets $F^k(E_{ij}\cap\{N>k\})$ at different ages $k$ are disjoint because the last entrance is unique. Flux preservation gives
\begin{equation}
 \int_{\Omega}(\sigma^--\sigma^+)\,d\nu
 =\sum_{i,j}\int_{E_{ij}}\sum_{k=0}^{N(z)-1}
 (\sigma^--\sigma^+)(F^kz)\,d\nu(z)
 =\ccflux-\hhflux .
 \label{telescope}
\end{equation}
An invariant component integrates to zero by a change of variables. The inner sum telescopes to $\mathbf1_{\{i=C\}}-\mathbf1_{\{j=H\}}$. It counts a reflection even after several turns. Additional boundaries would require their own entry or exit terms. This identity concerns the chosen two cuts and branch. It does not count all crossings of $Z=0$ in the full field.

\noindent\emph{Current derivative.}---%
For a smoothly continued orbit $\Gamma(u)$ with displacement $V_j=\partial_{u_j}\mathbf X$, integration by parts gives
\begin{equation}
 \frac{d\act(\Gamma)}{du_j}=\oint_\Gamma\partial_{u_j}\mathbf A\cdot d\mathbf X
 +\int_0^T\mathbf B\cdot(V_j\times\mathbf X')\,d\phi
 =\oint_\Gamma\partial_{u_j}\mathbf A\cdot d\mathbf X .
\end{equation}
The endpoints cancel under the section identification and $\mathbf X'\parallel\mathbf B$. For circuit potentials $\mathbf A_j$ per unit current the vacuum gradient used to enforce Eq.~(4) of the Letter is
\[
 \frac{\partial\gap}{\partial I_j}=
 \oint_{X_+}\mathbf A_j\cdot d\mathbf X
 -\oint_{X_0}\mathbf A_j\cdot d\mathbf X .
\]
The partial derivative in the general formula is taken at fixed position and must include any induced field response.

\section{Analytic illustrations and a limit on the positive-part rule}
\subsection{The Hamiltonian in Fig.~2}
To separate changes of stability, orbit count and saddle ordering, we use
\begin{equation}
 V(\alpha)=x-\lambda(x-x^3/3)-\tfrac14 b\cos 2\alpha,\quad
 x=\cos\alpha,\qquad H=-p^2/2-V(\alpha).
\end{equation}
The Letter uses $b=0$. Eliminating $p$ gives the action $\int_0^1[V(\alpha)-\dot\alpha^2/2]\,dt$. At fixed mean angle the constant path is stationary under zero-mean variations and has action $V$. In the velocity variable $u=-p$ the section one-form is $-u\,d\alpha$. The linearized flow at a stationary angle has generator $\bigl(\begin{smallmatrix}0&-1\\V''&0\end{smallmatrix}\bigr)$ in $(\alpha,p)$. Fixing the curvature fixes the full time-one linearization.

\begin{center}
\begin{minipage}{.78\linewidth}
\makeatletter\def\@captype{figure}\makeatother
\centering
\includegraphics[width=\linewidth]{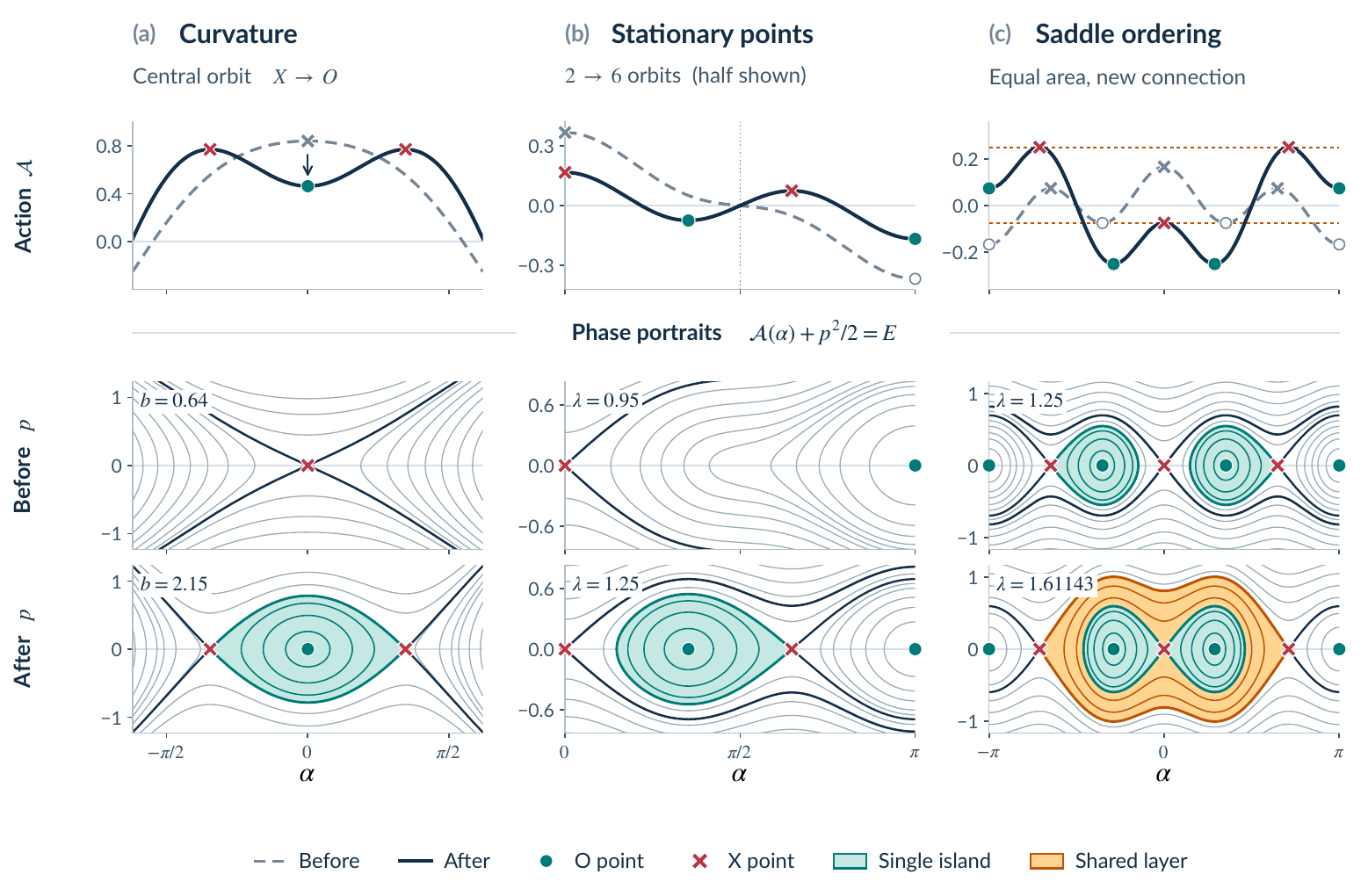}
\caption{\label{oldmodel}Three changes of island structure. Each upper panel compares action curves before and after changing a parameter. The two phase portraits beneath show the corresponding invariant curves. The ordinate here is $p=-u$. (a) Curvature reversal. (b) Birth of two stationary points on each side, shown on one half-period. (c) The matched wells of Fig.~2(a),(c) in their full angular period.}
\end{minipage}
\end{center}

At $\lambda=0$, changing $b$ through unity reverses the curvature $b-1$ at the origin. At $b=0$, the principal curvatures at $0,\pi$ are always $-1,+1$, but $V'=-\sin\alpha(1-\lambda\sin^2\alpha)$ develops double zeros at $\pm\pi/2$ for $\lambda=1$. Their splitting gives six stationary points. For $\lambda>1$ the outer maximum is at $\alpha_X=\arccos(-\sqrt{1-1/\lambda})$. Set $E_b=\min(V(0),V(\alpha_X))$. The area of the positive-side well is
\begin{equation}
 S=2\int_0^{\alpha_X}\sqrt{2[E_b-V(\alpha)]_+}\,d\alpha .
\end{equation}
At $\lambda=4/3$ one has $V=\cos(3\alpha)/9$. Below this threshold $\partial_\lambda V(\alpha_X)>\partial_\lambda V(\alpha)$ in the well. Above it $\partial_\lambda V(0)<\partial_\lambda V(\alpha)$. This proves the change of sign of the area derivative away from the threshold. The two end panels of Fig.~2 use $\lambda=1.25$ and $1.61142595765$, both giving $S=1.177193640$.

At the lower saddle, incident speeds in the band between the saddle energies satisfy $0<|u|<\sqrt{2|\gap|}$. The one-direction crossing rate is $\int_0^{\sqrt{2|\gap|}}v\,dv=|\gap|$, $v=|u|$. Time-one sampling resolves the reflected passages in the paired examples. A return to the same end requires at least $\pi/\sqrt{\|V''\|_\infty}>1$ by the zero-endpoint Poincar\'e inequality applied to the displacement from that saddle. A trip across the well also takes longer than one step, since the width $\alpha_X$ exceeds the largest speed in this band.

\subsection{An equal-area pair with all six fixed linearizations}
\begin{center}
\begin{minipage}{.82\linewidth}
\makeatletter\def\@captype{figure}\makeatother
\includegraphics[width=\linewidth]{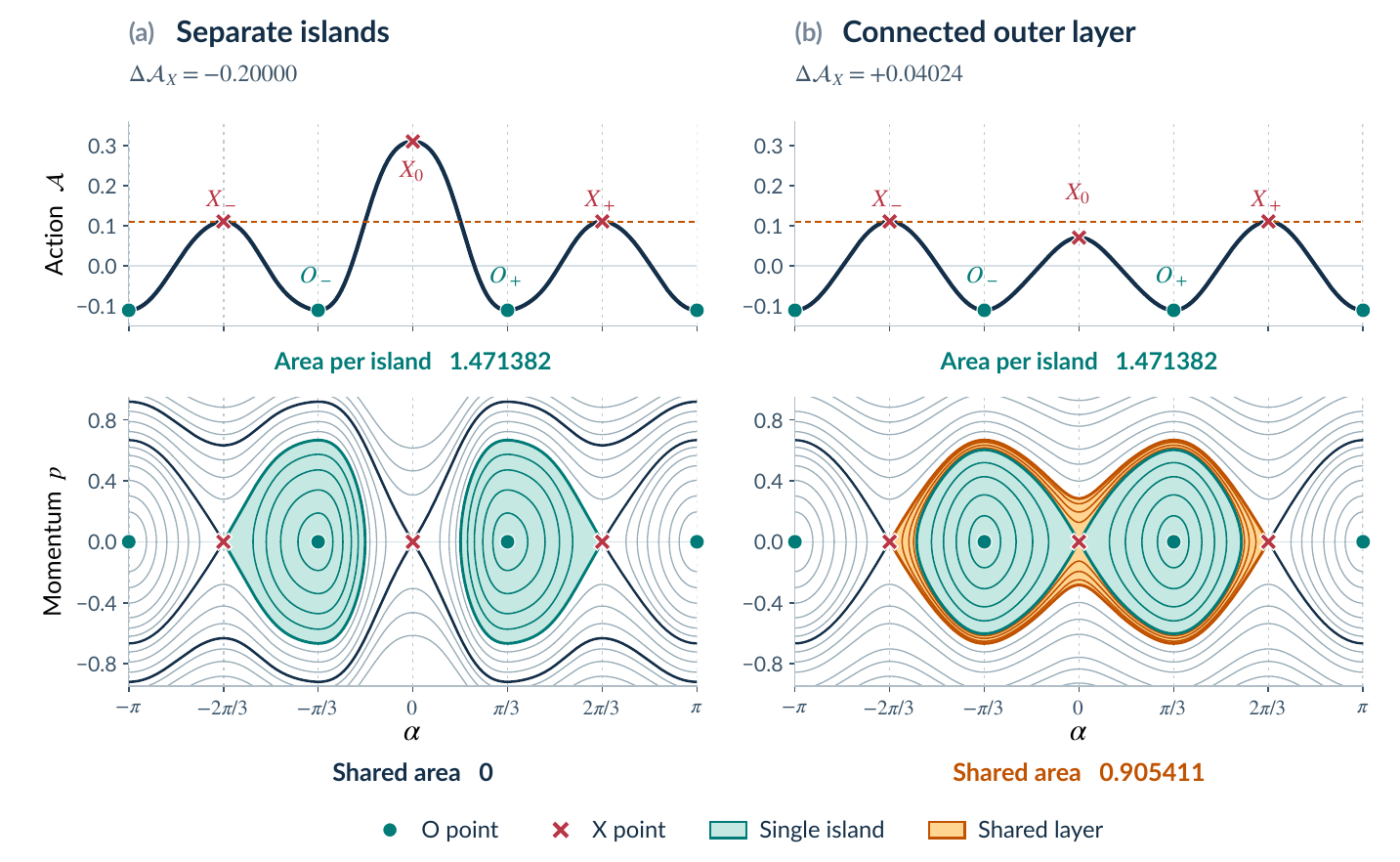}
\caption{Moving just the central stationary value. All six labeled or symmetry-related fixed points have identical positions and tangent matrices in the two portraits. The shared area counts both sides of the outer layer and excludes the two teal regions. Here $\Delta\act_X=\gap=V(X_+)-V(X_0)$.}
\end{minipage}
\end{center}

For a stronger example, set $x=\cos\alpha$, $-1/10\le h\le1/5$ and
\begin{equation}
 V_h=\cos(3\alpha)/9+h f(x),\qquad
 f(x)= (1+x)^2(4x^2-1)^3(10-9x)/108 .
\end{equation}
At $x=1$, $f=1$ and $f'=0$. The zeros at $-1$ and $\pm1/2$ have orders two and three, respectively. Hence the curvatures at $j\pi/3$ remain $-(-1)^j$ and only the central stationary value moves. In particular $\gap=-h$. The derivative in $x$ factors as $(4x^2-1)(1+hg)/3$ with $g=3f'/(4x^2-1)$. On four equal subdivisions of $[-1,1]$ the degree-six Bernstein coefficients of $g$ lie in $[-733/360,3581/432]$, so $1+hg>0$ throughout.

No nonconstant time-one orbit of zero winding is missing. Multiplying $\ddot\alpha=-V_h'(\alpha)$ by $\alpha-\bar\alpha$ and integrating by parts gives $4\pi^2\|\alpha-\bar\alpha\|_2^2\le\|\dot\alpha\|_2^2\le\|V_h''\|_\infty\|\alpha-\bar\alpha\|_2^2$. The Fourier coefficient bound $1+|h|\,2243/216<3.08$ excludes such an orbit. The potentials of Fig.~2 also satisfy the required bound $<4\pi^2$.

For $S(h)$ the upper limit is $2\pi/3$. The integrand has one peak of height at most $4/3$ and total variation at most $8/3$. A 96-cell midpoint sum with error bounded by the mesh size times this variation gives
$1.027<S(-0.1)<1.144<1.413<S(0.2)<1.531<16/9=S(0)$.
Continuity supplies an equal-area partner for $h=0.2$ at negative $h$. Numerical solution gives $h\simeq-0.0402367510$. The included rational bounds and contour integration check the construction independently.

\clearpage
\subsection{Coexisting reflections in a perturbed standard map}
Consider the standard map $p'=p+2\sin q,\ Q=q+p'$ with $q$ modulo $4\pi$. Count passages in the lift between $0$ and $2\pi$. For $\eta=-p\,dq$ its action is $S(q,Q)=2\cos q-\tfrac12(Q-q)^2$, giving $dS=-p'\,dQ+p\,dq$. Both bounding saddles have action $2$. Starting with first interior point $(q,p)=(1,1.1)$, the heights including the preceding exterior point and the first exit are
\[
 -0.1,\quad 1,\quad 3.78294,\quad 5.36933,\quad 5.37199,\quad 3.79417,\quad 1.00188,\quad -0.10544 .
\]
All the inequalities defining this reflection are strict. An open neighborhood therefore reflects at the left end, and $(q,p)\mapsto(2\pi-q,-p)$ supplies a second one at the right end. Thus $\gap=0$ permits positive fluxes at both ends. In general, writing $m=\min(\ccflux,\hhflux)$, Eq.~(\ref{telescope}) gives $\ccflux=[\gap]_++m$ and $\hhflux=[-\gap]_++m$. Only when $m$ is negligible do the two positive parts predict the individual fluxes.

For Fig.~3(e) add $\epsilon\sin(q/2)$ to the kick. The action gains $2\epsilon\cos(q/2)$, so $\gap=-4\epsilon$. Both ends remain hyperbolic and $\partial_p Q=1$. Reflection persists on smaller neighborhoods for sufficiently small perturbations by continuity. We integrate their respective exit classes independently, allowing any number of turns up to the tracing limit.

Write $L=2\pi$, $K(q)=2\sin q+\epsilon\sin(q/2)$ and $\sigma=+1,-1$ at C,H. For the first interior point let $x=q,L-q$ respectively and $p=\sigma(x+v)$ with $v\ge0$. For $v>w=[L-2x-\sigma K(q)]_+$ the next step exits opposite. Thus sampling $(x,t)$ uniformly in $(0,L)\times(0,1)$ with $v=tw$ and weight $Lw$ covers all possible reflections. After the first interior iterate any continuing passage has $|p|<L$. A positive-area set of never-exiting entries would generate disjoint equal-area images in this finite strip, which is impossible. The same argument in reverse time handles missing past entrances. This measure argument does not classify individual long transients.

For each end and each of 17 values $\epsilon=-0.40,-0.35,\ldots,0.40$ we averaged eight independent scrambled Sobol estimates of $2^{19}$ points each. The largest standard error across scrambles was $0.00091$ or less. The mean weight per end still unclassified after 4096 iterates was below $0.000070$ at every parameter. We excluded it from the reflected areas. The maximum absolute discrepancy between the measured difference and $-4\epsilon$ was below $0.0018$. Sampling errors are empirical estimates.

\begin{center}
\begin{tabular}{rrrrrr}
\toprule
$\epsilon$ & $\gap$ & $\ccflux$ & $\hhflux$ & $\ccflux-\hhflux-\gap$ & $10^5 U$\\
\midrule
-0.40 & 1.6 & 1.59987 & 0.00000 & -0.00013 & 6.97\\
-0.30 & 1.2 & 1.20001 & 0.00020 & -0.00019 & 5.19\\
-0.20 & 0.8 & 0.82605 & 0.02558 & 0.00047 & 0.93\\
-0.10 & 0.4 & 0.51789 & 0.11685 & 0.00104 & 3.88\\
0.00 & 0.0 & 0.27664 & 0.27705 & -0.00042 & 8.11\\
0.10 & -0.4 & 0.11676 & 0.51716 & -0.00040 & 4.01\\
0.20 & -0.8 & 0.02576 & 0.82573 & 0.00003 & 1.65\\
0.30 & -1.2 & 0.00016 & 1.20019 & -0.00003 & 3.70\\
0.40 & -1.6 & 0.00000 & 1.60007 & -0.00007 & 6.02\\
\bottomrule
\end{tabular}
\end{center}
Every second point of Fig.~3(e) is shown in model area units per iterate. $U$ sums the mean unclassified weights of both ends. Residuals use unrounded data. A displayed zero means no reflection was detected. The table reports sample means, with extra digits for comparison to the archived estimates.

At $\epsilon=0.10$ both areas exceed their respective lower bounds by about $0.117$. Equal actions at $\epsilon=0$ therefore illustrate a different possibility from Fig.~2(b) of the Letter. Symmetry enforces equality here, but the two nonzero areas were integrated separately. No symmetry or action difference was used to infer either measurement.

\clearpage
\section{W7-X fields and constrained continuation}
\subsection{Geometry, normalization and orbit counting}
We use the \href{https://github.com/hiddenSymmetries/simsopt/blob/05258a65d5673ae66475fa7eef951bca0e6d123b/src/simsopt/configs/W7-X.dat}{SIMSOPT W7-X.dat Fourier filaments} (commit \texttt{05258a65d5673ae66475fa7eef951bca0e6d123b}). Five nonplanar and two planar shapes of order 48 generate 70 filaments by rotation and stellarator symmetry, reversing the current under the stellarator reflection with the adopted parametrization. Let $v=I/I_{\rm ref}$ with signed effective current $I_{\rm ref}=-1\,402\,380$ ampere-turns. The control coils are off. The model omits winding-pack thickness, installation errors and plasma currents. The reference follows the high-transform scan by Davies \emph{et al.}, \href{https://arxiv.org/abs/2607.14722v2}{arXiv:2607.14722v2}. At the fold
\begin{equation}
 v_f=(1,1,1,1,0.7719744340718271,-0.23,-0.23).
\end{equation}
A return at $\phi=0$ advances by four field periods in the symmetry quotient. Five such returns make four full laboratory turns. We shoot $O_0$ on the symmetry plane $\phi=\pi/5$ and the other orbits at $\phi=0$. We group cyclically related section points on an orbit. The six identified orbits are $X_0,O_0,O_\pm,X_\pm$. We count only the tracked resonant branches.

\subsection{Holding two residues fixed}
We evaluate Greene's residue $\res=(2-\mathrm{tr}\,DF)/4$ on each periodic orbit. Work in an orthonormal basis for changes satisfying $\sum_{i=1}^5\delta v_i=\delta v_6+\delta v_7=0$. Let $J$ be the two-row derivative of $(\res_{X_0},\res_{O_0})$ and $g=\nabla D$ at the fold, both in this basis. We compute $J$ by symmetric current steps of $2\times10^{-6}$ and $g$ by the critical-line integral. Section~VII gives the fold calculation. We use
\begin{equation}
 d=(1-J^\dagger J)g,\qquad u=-d/\|d\|,\qquad
 v=v_f+t u+J^\dagger y ,
\end{equation}
where the changes in the last expression are embedded back in circuit space and $\dagger$ denotes the Moore--Penrose inverse. Since $JJ^\dagger=1$ and $Ju=0$, the implicit function theorem gives $y(0)=y'(0)=0$ on the local residue level set. Consequently $a=\|d\|$. We reshoot both principal orbits and update a two-dimensional inverse Jacobian by a secant step until each residue differs by less than $5\times10^{-12}$ from its target, $-0.0010643667507284$ or $0.1481614110000344$. The 60 stored states include points used for root finding. The largest error is below $4.97\times10^{-12}$. This tolerance refers to the solver.

\begin{center}
\begin{tabular}{lrrrrrrr}
\toprule
 & NPC 1 & NPC 2 & NPC 3 & NPC 4 & NPC 5 & PC A & PC B\\
\midrule
$u$ (seven)&$-0.658288$&$-0.223378$&0.246284&0.490977&0.144405&$-0.311603$&0.311603\\
$u$ (five)&$-0.707934$&0.635521&$-0.103357$&$-0.097604$&0.273375&0&0\\
$v_{\rm A}$&0.994727&0.998218&1.001985&1.003936&0.773109&$-0.232480$&$-0.227520$\\
$v_{\rm B}$&0.985073&0.994992&1.005682&1.011156&0.775072&$-0.236936$&$-0.223064$\\
\bottomrule
\end{tabular}
\end{center}
\noindent Full precision is given in \texttt{forecast.json}, \texttt{npc\_plan.json} and \texttt{paired.csv} for the constrained paths. For seven circuits $\|d\|/\|g\|=0.02037$. The constrained direction thus requires $49.1$ times the unconstrained current-change norm for the same infinitesimal fold displacement under the sum restrictions. This ratio concerns a local Euclidean norm, with no implication for power or supply feasibility.

\subsection{Matched fields and independent optimization endpoint}
The table lists the coordinates and residues of the two fields in Fig.~1. Symmetry partners have opposite heights, equal radii and equal residues. The matched quantities are the two principal residues and the sectional flux inside each secondary island. Both the positions and the secondary residues can vary.
\begin{center}
\begin{tabular}{lrrrrrr}
\toprule
 & $R_{\rm A}$ (m) & $|Z_{\rm A}|$ (m) & $\res_{\rm A}$ & $R_{\rm B}$ (m) & $|Z_{\rm B}|$ (m) & $\res_{\rm B}$\\
\midrule
$X_0$ &6.178300&0&$-0.00106437$&6.182473&0&$-0.00106437$\\
$O_0$ &6.163138&0&0.14816141&6.168240&0&0.14816141\\
$O_\pm$ &6.169279&0.140234&0.00128831&6.176005&0.118794&0.00166440\\
$X_\pm$ &6.153606&0.230564&$-0.00322569$&6.148649&0.268737&$-0.00743003$\\
\bottomrule
\end{tabular}
\end{center}
In Fig.~4 we start again from A and solve a separate problem (Sec.~VI). The changes from A to the optimized field in the same circuit order are $(5385.14,1741.20,-2023.69,-3971.78,-1130.88,2477.69,-2477.69)$ ampere-turns, rounded individually. The largest fractional change in a single circuit is $0.777\%$. The file \texttt{control\_steps.csv} gives all seven normalized currents at each step.

\clearpage
\section{First exits, occupancy and repeated circulation in W7-X}
\subsection{Measuring the two reflected fluxes}
Both axes in Fig.~3(d) use $\operatorname{asinh}(x/0.001)$ with physical tick labels. We calculated first exits retrospectively on stored maps, independently of the actions and invariant manifolds. Let $q_e$ be the height of an end and $\epsilon=+1$ at C, $-1$ at H. For $0<\tau<1$ and $u=|Q-q|$, a passage starts with
\begin{equation}
 q=q_e-\epsilon\tau u,\quad Q=q+\epsilon u,\qquad
 d\nu=B_\phi(r(q,Q),q)\,|\partial_Q r(q,Q)|\,u\,d\tau\,du .
\end{equation}
Trace from $(s(q,Q),Q)$ until the first return outside $c<Z<h$. Integrate the incident measure for each exit class. The two incident populations are sampled independently at C and H. Figure~3(d) uses twelve states of the original scan including A, B and the estimated threshold, plus thirteen states concentrated near the switch. The remaining records comprise the optimization (A plus eight accepted steps) and ten finer maps. There are 44 maps at 33 distinct current vectors.

For the primary estimate we use 16 Gauss nodes in $\tau$, scan $1\,\mu{\rm m}\le u\le18$ mm on a combined power and logarithmic mesh, and check for at most one interval of reflected entries at each node. We bisect each observed transition 23 times, then use eight Gauss nodes in $u$ to integrate the flux density. Repeating with 24 nodes in $\tau$ and $1.5\,\mu{\rm m}\le u\le16$ mm changes the flux difference by at most $5.22\times10^{-8}\uw$. All sampled passages finish within the respective limits of 1024 and 1536 returns. The omitted incident weight below the primary lower cutoff is less than $4.24\times10^{-8}\uw$ per end. A separate test without the interval assumption uses $65\,536$ Sobol points per end in each of eight fields, up to $u=19$ mm. We cannot exclude unresolved intervals, reflections beyond the patches, or other resonance families.

The primary maps in this test use 256 nodes per filament and 448 collocation intervals. The refined maps use 320 and 640. The largest change in the measured difference on the ten pairs is below $6.7\times10^{-9}\uw$. Bounding each Chebyshev series below by its constant coefficient minus the sum of the absolute values of the other coefficients gives $\partial_Qr,-\partial_qs>0.032$. The largest sampled relative defect of the flux measure on $67\times33$ grids is below $3.9\times10^{-10}$. The turning integral in Eq.~(\ref{turn}) agrees with the first-exit difference to $4.18\times10^{-8}\uw$. Differences from the original orbit actions are below $6.1\times10^{-8}\uw$ across both scans and $7.17\times10^{-7}\uw$ across all maps, including step five of the optimization. The derivative bounds exclude folds of the fitted branches within the patches. They do not certify global uniqueness. No sampled entrance remained unclassified at the limits above. The residuals do not bound missed flux outside the sampled domains.

\subsection{Entry flux and occupied section flux}
The disjoint sets used in Eq.~(\ref{telescope}) give a second identity when each interior point has weight one. The section flux occupied by the passages of a given type is $\sum_{k\ge0}\nu(E_{ij}\cap\{N>k\})=\int_{E_{ij}}N\,d\nu=\Phi_{ij}\langle N\rangle_\nu$. This counts points within a visit to one strip. Residence times are in returns. Table entries use unrounded factors and fluxes in $\mu$Wb, with the entry column per return.
\begin{center}
\begin{tabular}{lcrrrr}
\toprule
Field& End & Entry & Mean $N$ & Occupied & Section grid\\
\midrule
A & H &0.439667&124.748&54.847&54.839\\
Step 1 & H &0.217563&141.724&30.834&---\\
Step 2 & C &0.016202&203.631&3.299&---\\
Step 8 & C &1.000010&104.284&104.285&104.287\\
B & C &3.921630&72.384&283.862&283.869\\
\bottomrule
\end{tabular}
\end{center}
For each row we sampled the measured reflection band with four scrambled Sobol sets of $16\,384$ points in $(\tau,u^2)$ and weighted by incident flux. Independently, we classified section points by tracing forward and backward for up to 640 returns. Figure~3(a),(b) uses $400\times480$ cells within $|\delta R|<0.49$ mm. The last column uses $752\times896$ within $0.52$ mm. In the larger observation window of Fig.~1, all four batches in A exit through the upper height limit by return 309. In B, $65\,535$ of $65\,536$ remain and change sides at least twice by 512 returns. The remaining line stays and passes the test by 1024 returns. The finite-window count in Fig.~1 is a separate measurement (Sec.~V).

\clearpage
\section{Independent manifold and retention measurements}

The first-exit test in Sec.~IV uses only section crossings. A different construction measures the one-way flux $\wflux$ carried across $Z=0$ by the shared layer in one return. This was the original independent check on the signed prediction. It also supplies the orange circles in Fig.~4(b). We do not equate a general first reflection with long-term survival.

\begin{center}
\begin{minipage}{.96\linewidth}
\makeatletter\def\@captype{figure}\makeatother
\includegraphics[width=\linewidth]{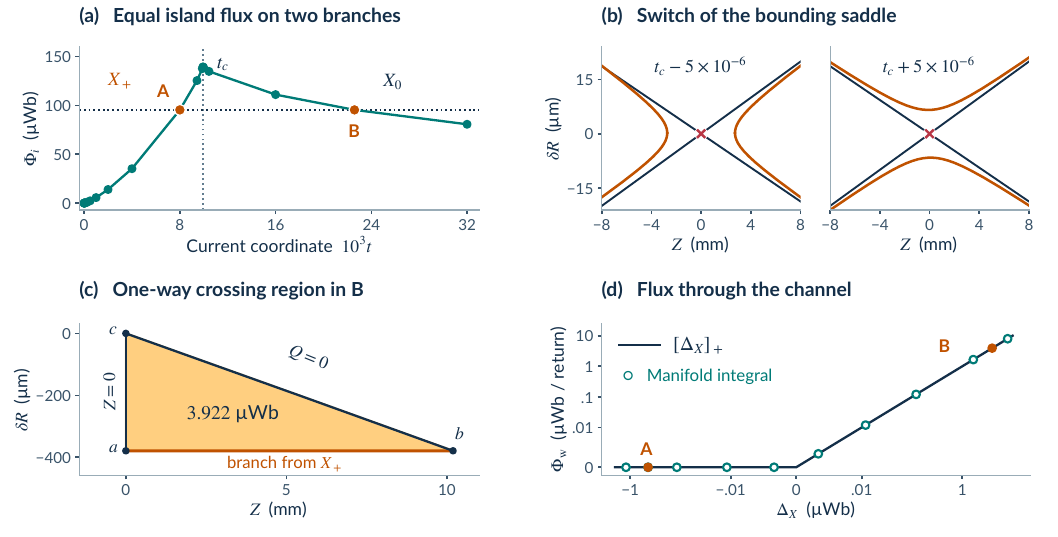}
\caption{\label{wedge}The continuation and the crossing wedge. (a) The saddle limiting a single island changes from $X_+$ to $X_0$. (b) Branches from $X_0$ (navy) and $X_\pm$ (orange) on opposite sides of the action crossing. (c) Wedge bounded by $Z=0$, the preimage of this cut ($Q=0$), and the unstable branch from $X_+$ in field B. (d) Direct wedge quadrature and the positive-part prediction on axes scaled as in Fig.~3(d) of the Letter.}
\end{minipage}
\end{center}

The action ordering changes at $t_c\simeq0.00993221$. At $t_c-5\times10^{-6}$ the inward branch turns $2.73$ mm short of $Z=0$. At $t_c+5\times10^{-6}$ it crosses with $13.2\,\mu$m between opposite branches. All six orbits persist. These are static configurations. Here reconnection refers to separatrix connectivity across the sequence.
We first found a change of boundary at large amplitude and then located $\gap=0$ by root finding on the constrained path. We recorded the action predictions at ten states before integrating their wedges. Five closed cases span $-1.20692\le\gap/(\mu\mathrm{Wb})\le-0.0011937$. The five open cases are given below. The forward and backward calculations use separate arcs. In the central range $|Z|\le75$ mm the corresponding branches differ radially by less than $5\times10^{-12}$ m in these open maps. This finite precision cannot establish an exact heteroclinic connection.
\begin{center}
\begin{tabular}{rrrr}
\toprule
$t$ & $\gap$ ($\mu$Wb) & Forward ($\mu$Wb/return) & Backward ($\mu$Wb/return)\\
\midrule
0.009937212 &0.00119400&0.00119402&0.00119402\\
0.009982212 &0.01195297&0.01195299&0.01195299\\
0.010432212 &0.12082410&0.12082413&0.12082413\\
0.016000000 &1.65751930&1.65751932&1.65751932\\
0.032000000 &7.97716741&7.97716742&7.97716742\\
\bottomrule
\end{tabular}
\end{center}

We chose $t_A=0.008$ and solved $\Phi_i(t_B)=\Phi_i(t_A)$ in $[0.016,0.032]$, obtaining $t_B=0.02259156936724$. The fluxes are $95.3764663$ and $95.3764653\uw$. Repeating the manifold calculation on another grid gives $95.3764672$ and $95.3764665\uw$. The maximum radial widths are $0.37449$ and $0.39474$ mm. The principal residues differ by at most $2.63\times10^{-12}$, while secondary residues and positions differ. The saddle gaps are $-0.439667$ and $+3.921630\uw$. In B, $b$ lies at $Z=10.1893$ mm and the radial depth at the cut is $379.11\,\mu$m. We use 120 Gauss nodes in $Z$ and five in radius for the wedge.

\clearpage
\subsection{A one-way wedge}
Use $\eta$ and $F$ from Sec.~I and let $\mathcal S(z)$ be the action along the return segment from $z$ to $Fz$ in a common gauge. The endpoint variation gives $F^*\eta-\eta=d\mathcal S$. For the action--flux construction see \linkdoi{10.1016/0167-2789(84)90270-7}{MacKay, Meiss, and Percival (1984)} and \linkdoi{10.1063/1.4915831}{Meiss (2015)}. In this construction only, $c,h$ denote the section points themselves. Write $L=\{Z=0\}$, $c=X_0$, and $h=X_+$. In Fig.~\ref{wedge}(c) the inward unstable branch from $h$ meets $F^{-1}L$ at $b$ and $L$ at $a=Fb$. Consider the oriented boundary from $c$ to $b$ along $F^{-1}L$, then to $a$ along the branch and back to $c$ along $L$. The image of the first segment runs from $c$ to $a$. The branch segment from $h$ to $b$ maps onto that from $h$ to $a$. Hence
\begin{align}
 \int_{c\to a}\eta-\int_{c\to b}\eta &= \mathcal S(b)-\mathcal S(c),&
 \int_{b\to a}\eta &= \mathcal S(b)-\mathcal S(h).
\end{align}
Adding the boundary contributions gives $\mathcal S(c)-\mathcal S(h)$. By Stokes' theorem its magnitude is the wedge flux. In the open ordering $\mathcal S(h)>\mathcal S(c)$ this equals $\gap$. When the branch turns back before the cut, the corresponding shared wedge is empty. For the resolved geometry this gives $\wflux\simeq[\gap]_+$, consistent with the measured C-to-C flux. The wedge shown counts motion from positive to negative $Z$, while entry at C in Sec.~IV is from negative to positive $Z$. Symmetry relates the two directions. A different cut or additional lobes can require more terms. The wedge flux is one directional contribution. Oppositely directed crossings cancel in the signed flux through the cut. The action difference of an elliptic and a hyperbolic orbit generally measures a different surface flux from the sectional area $\Phi_i$.

\subsection{Finite-time retention}
Define $\delta R=R-r(Z,Z)$ separately for each field and $W=\{|Z|<0.282\,\mathrm m,\ |\delta R|<0.56\,\mathrm{mm}\}$. The shear has unit Jacobian. For a $448\times480$ grid of cell centers on the positive side we integrate the initial flux of points in $\bigcap_{j=0}^{512} F^{-j}W$ whose sequence of return heights changes sign at least twice. Side changes between return sections do not enter the test. The results are $0$ and $283.857\uw$. A $224\times240$ grid gives $0$ and $283.845\uw$. With $0.70$ mm half-width, $320\times384$ cells and 1024 returns we obtain $0$ and $283.862\uw$. The finite-time classification makes no assertion about infinite-time survival. Figure 1 shows eight interior launches on one side and their reflections. The exterior probes start at 41 equally spaced heights between $-0.27$ and $0.27$ m on each of $\delta R=\pm490\,\mu$m, plus 18 radii on each side of the central saddle at $Z=0$. Of these 118 probes, 0 in A and 26 in B pass the retention and repeated-crossing test. Only the grid supplies the quoted statistics.

One-step flux across the midplane includes trajectories that later leave the window. For A and B the totals are $8.5720$ and $8.5059\uw$ on the fine grid. The total flux remaining is $95.3406$ and $379.2369\uw$, respectively. The entry calculation of Sec.~IV samples a different ensemble from this grid. The close agreement between occupied and recurrent flux in B is an empirical check for this window. A shows why an occupancy alone cannot certify persistence.

\subsection{Vacuum-field resolution}
All W7-X calculations use the same Fourier filaments. For the continuation, the constrained solver uses 256 nodes per filament and 512 four-stage Gauss collocation intervals. We reevaluate periodic actions with 384 nodes and 768 intervals. Two sets of local maps for the original positive steps use 256 and 320 nodes with 384 and 640 intervals. The largest relative difference in island flux is about $5.1\times10^{-8}$. Independent explicit fourth-order Runge--Kutta integration directly from the filament field checks selected periodic lines. Across the cases recomputed with 8192 steps, closure errors stay below $1.7\times10^{-11}$ m and absolute residue discrepancies below $10^{-10}$. The maps interpolate the endpoint radii in $(q,Q-q)$ on tensor Chebyshev grids. For example, the bilateral map of B uses $35\times9$ nodes on $|q|\le0.366$ m and $|Q-q|\le0.027$ m. These comparisons check discretization within the idealized model. In particular, the solver tolerance on the residue constraints is smaller than the cross-integrator uncertainty.

For the separate optimization in Sec.~VI we repeated the direct Runge--Kutta check with 320 filament nodes and 8192 steps at the initial and final currents. Closure errors are below $1.51\times10^{-11}$ m for all six lines and changes in the principal residues are below $1.3\times10^{-12}$. At each accepted step we also recomputed the periodic actions using 384 nodes and 768 intervals. The maximum change from the original prediction was $1.12\times10^{-6}\uw$ on the first pass and $7.66\times10^{-7}\uw$ after reshooting. We kept the original predictions for comparison with the measured wedges.

\clearpage
\section{Opening a channel and estimating the current margin}

We minimize $\|\mathbf I-\mathbf I_A\|_2^2$ by sequential quadratic programming at fixed principal residues and fixed planar and nonplanar current sums. We start from A without the continuation tangent or the currents of B. Write $v=v_{\rm A}+E^T x$ in the normalization of Sec.~III. The rows of $E$ are orthonormal contrasts within the five nonplanar and two planar circuits (four and one Helmert rows), so $\|\delta I\|=|I_{\rm ref}|\|x\|$. In $\mu$Wb we impose $L=1.00001$ for a target of 1 and require the final direct measurements to lie in $[1,1.0001]$. The island flux is free.

Let $e$ denote the two principal residue errors relative to A, $J=\partial e/\partial x$ from centered steps of $2\times10^{-6}$, and $g=\nabla_x\gap$. If $a_{j,s}$ is the integral of the vector potential per unit $v_j$ in Wb along $X_s$ for $s=+,0$, then $g=10^6 E(a_+-a_0)$ by Sec.~I. Each orbit solve supplies these integrals. At each iterate we solve
\begin{equation}
 \min_z \tfrac12\|z\|^2,\qquad J(z-x)=-e,\qquad
 g^T(z-x)\ge L-\gap .
\end{equation}
Set $z_0=J^\dagger(Jx-e)$ and $p=(1-J^\dagger J)g$. For $p\ne0$ the minimizer is $z=z_0+p[L-\gap-g^T(z_0-x)]_+/\|p\|^2$. We cap $\|z-x\|$ at $10^{-3}$ before a secant correction in the row space of $J$ restores both residues. All eight steps were accepted without halving. We stop when $|\gap-L|<2\times10^{-7}$ and the projection of $x$ onto $\ker J\cap g^\perp$ has norm below $5\times10^{-5}\|x\|$. Absolute residue errors stayed below $2.66\times10^{-13}$.

\textit{Direct flux at A.} For each vector in an orthonormal basis of $\ker J$ we applied steps of $\pm2\times10^{-6}$ (about $2.805$ ampere-turns), restored both residues and traced the invariant branches. All six turn back more than 55 mm short of $Z=0$. The wedge flux and its three centered derivatives vanish. The linearized wedge constraint is infeasible. This test compares local gradients only.

\textit{Current margin to equal actions.} Let $T$ be the tangent space preserving both current sums and both residues, and $\Pi_T$ its orthogonal projector. Express $I$ in kiloampere-turns. The projected sensitivity is $G_T=\|\Pi_T\nabla_I\gap\|_2=10^3\|p\|/|I_{\rm ref}|$ for $I_{\rm ref}$ in ampere-turns. The shortest linearized displacement to equal actions is parallel to the projected gradient. For $G_T>0$,
\begin{equation}
 d_{\rm lin}=\min_{\delta I\in T}\left\{\|\delta I\|_2:\gap+\nabla_I\gap\cdot\delta I=0\right\}
 =\frac{|\gap|}{G_T}.
 \label{margin}
\end{equation}
For either desired sign $s=\pm1$, the smallest linearized value of $s\gap$ over $\delta I\in T$, $\|\delta I\|_2\le\epsilon$, is $s\gap-\epsilon G_T$. A positive value preserves the ordering in this model. The reference is equal reflected fluxes, which may both be nonzero. Step 2 reverses the sign at $2.80$ kiloampere-turns from A, below $d_{\rm lin}$ at A. The final estimate of $4.968$ kiloampere-turns concerns equality. Maintaining the $1\uw$ target would require measuring the margin to that target instead. Errors outside $T$ require a separate analysis.

\textit{Independent measurements.} We saved the currents and action predictions before measuring the wedges by independent integration. Figure~4(a) uses the later first-exit test. Step 6 first exceeds the target. The last two steps reduce the displacement to $0.266\%$ of the initial current norm. The last two columns use the local gradient at each step. Current norms and $d_{\rm lin}$ are in kiloampere-turns, fluxes in $\mu$Wb and $G_T$ in $\mu$Wb per kiloampere-turn. Forward and backward fluxes are per return.
\begin{center}
\begin{tabular}{rrrrrrrr}
\toprule
Step & $\|I-I_{\rm A}\|_2$ & $\gap$ & Forward & Backward & $\Phi_i$ & $G_T$ & $d_{\rm lin}$\\
\midrule
0 & 0.0000 & $-0.439667$ & 0 & 0 & 95.38 & 0.15418 & 2.852\\
1 & 1.4024 & $-0.217563$ & 0 & 0 & 115.43 & 0.16255 & 1.338\\
2 & 2.8048 & 0.016202 & 0.016202 & 0.016202 & 138.52 & 0.17081 & 0.095\\
3 & 4.2071 & 0.261487 & 0.261487 & 0.261487 & 131.05 & 0.17899 & 1.461\\
4 & 5.6095 & 0.518181 & 0.518181 & 0.518181 & 125.77 & 0.18709 & 2.770\\
5 & 7.0119 & 0.786189 & 0.786190 & 0.786190 & 121.38 & 0.19513 & 4.029\\
6 & 8.1077 & 1.003439 & 1.003439 & 1.003439 & 118.35 & 0.20138 & 4.983\\
7 & 8.0906 & 1.000011 & 1.000011 & 1.000011 & 118.39 & 0.20128 & 4.968\\
8 & 8.0906 & 1.000010 & 1.000010 & 1.000010 & 118.39 & 0.20128 & 4.968\\
\bottomrule
\end{tabular}
\end{center}
The largest difference from $[\gap]_+$ is below $7.54\times10^{-7}\uw$. At steps 0, 2 and 8 we refined the filament and orbit grids from $(256,448)$ to $(320,640)$, the map from $35\times9$ to $39\times11$ and the wedge quadrature from 96 to 168 height nodes. The refined final fluxes are $1.000010004$ and $1.000010003\uw$ per return. Figure~4 uses $19\times31$ probes on each side for the portraits. The positive-side launch grids of Sec.~V give repeated-crossing fluxes of $104.12$ and $104.32\uw$ at the endpoint on the coarse and fine grids, respectively. Total retained flux on the fine grid is $222.70\uw$.

At A and at the endpoint we compared the analytic gradient with centered differences using $(320,640)$ resolution and steps $10^{-6}$ and $2\times10^{-6}$. Relative norm errors were below $2.58\times10^{-6}$ before projection and $9.48\times10^{-5}$ after projection onto the residue tangent space. Recomputing $J$ with step $4\times10^{-6}$ gives a positive multiplier for $L-\gap$ and a stationarity residual of $3.94\times10^{-7}$ relative to $\|x\|$. Both eigenvalues of the Lagrangian Hessian on the common tangent space exceed $0.997$ for difference steps $10^{-4}$ and $5\times10^{-5}$. These tests support a local minimum in the specified current norm. Supply limits and winding loads were not modeled.

\clearpage
\section{Auxiliary calculation of island birth}

The fold at $t=0$ precedes the switch of reflection. We use the mismatch $D(q)$ of Sec.~I.
At a fixed point $\det M=1$ by flux conservation. Differentiating $Q=q$ gives $dr/dq=(1-M_{22})/G$ along the diagonal, whence
\begin{equation}
 D_q=(M_{11}-1)(1-M_{22})/G+M_{12}=-4\res/G,\qquad
 \act''=4B_\phi\res/G .
\end{equation}

At an ordinary fold $D=D_q=0$. The diagonal variation $U$ has $(U_R,U_Z)(0)=((1-M_{22})/G,1)$ and identical final components. At fixed $q$ endpoint displacements are radial and contribute zero in the chosen gauge. The closure and its first $q$ variation vanish at the fold. In Cartesian components, writing $\dot{\mathbf A}=\partial_t\mathbf A$ and $\mathbf X^{\prime}=\partial_\phi\mathbf X$,
\begin{equation}
 \partial_q\partial_t\act
 =\int_0^T(U_i\partial_i\dot A_j X'_j+\dot A_j U'_j)\,d\phi
 =\int_0^T U_i X'_j(\partial_i\dot A_j-\partial_j\dot A_i)\,d\phi=-B_{\phi f}D_t .
\end{equation}
Equivalently the integral is $\int_0^T\partial_t\mathbf B\cdot(U\times\mathbf X')\,d\phi$.
For the cylindrical implementation the orthonormal components are $(U_R,0,U_Z)$ and $(R',R,Z')$. For $k=D_{qq}$ we solve the second variational equation. If $Y'=f(Y,\phi)$, the forcing is $f_{YY}[U,U]$, evaluated by centered differences of $f_Y U$ at $Y\pm\epsilon U$. Let $w$ be the resulting final response with zero initial second variation. Enforcing equal end heights gives $k=w_R-(M_{11}-1)w_Z/G$. We extrapolate the two smallest offsets, $0.25$ and $0.125$ mm, quadratically in $\epsilon$.

\emph{Normal form.}---%
For the signs in W7-X let $x=q-q_f$, $p=R-r(q,q;t)$, and $a=-D_t>0$. For a transverse unfolding with $G\ne0$, $x=O(t^{1/2})$ and $p=O(t^{3/4})$. In these coordinates the linearization at the fold is a shear with unit diagonal. Thus $Q-q=Gp+o(t^{3/4})$ and $p_{\rm final}-p=-at+kx^2/2+o(t)$. Rescaling makes the map a small step of the leading flow with Hamiltonian
\begin{equation}
 H_f=Gp^2/2+atx-kx^3/6,\qquad \ell=(2at/k)^{1/2}.
\end{equation}
The saddle is at $x=\ell$, the center at $-\ell$, and the far turn at $-2\ell$. For $y=x/\ell$ the upper boundary is $p_+=\sqrt{2at\ell/G}\,(1-y)\sqrt{(y+2)/3}$. Integrating the two halves and using the limiting flux density gives
\begin{equation}
 \Phi_i\sim2B_{\phi f}\ell\sqrt{2at\ell/G}\int_{-2}^{1}(1-y)\sqrt{(y+2)/3}\,dy
 =\frac{24}{5}B_{\phi f}\sqrt{2at/G}\,\ell^{3/2}.
\end{equation}

\begin{center}
\begin{minipage}{.84\linewidth}
\makeatletter\def\@captype{figure}\makeatother
\includegraphics[width=\linewidth]{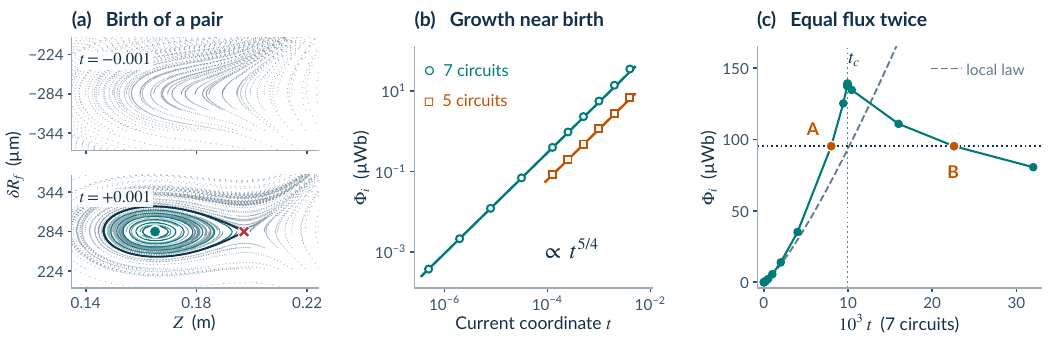}
\caption{Testing the local growth prediction in W7-X. (a) Poincar\'e sections below and above the fold with offsets from the same critical reference. (b) Independent island flux integrals (symbols) and the two predictions from the critical line (solid lines). (c) Extrapolation of the seven-circuit prediction (dashed) and the measured flux (teal). }
\end{minipage}
\end{center}
At $(R_f,Z_f)=(6.16101655,0.18047051)$ m we find $B_{\phi f}=2.054832$ T, $G=25.74207$ and $k=0.00684646\,\mathrm m^{-1}$. With seven circuits, $a=0.885108$ mm predicts a coefficient of $29.65712\mw$ for $t^{5/4}$. Fixing the planar currents and repeating the projection gives $a=0.256825$ mm and $6.31584\mw$. Each prediction preceded its area measurements.

We iterate segments along the expanding and contracting eigendirections forward and backward to their first turns in $Z$. Between the arcs enclosing the center we use six-point Gauss quadrature on radial chords and Simpson integration on a grid clustered at both ends in $Z$. At $t=2^j/8000$, $j=0,\ldots,3$, the measured fluxes exceed the two predictions by $2.2$--$7.2\%$ and $1.2$--$3.9\%$. The respective log-log slopes are $1.27254$ and $1.26252$. Four later seven-circuit steps $t=4^{-j}/8000$, $j=1,\ldots,4$, give $1.25245$. The smallest islands approach map precision. At $t=0.032$ the seven-circuit prediction is $401.39\uw$ versus $80.65\uw$ measured.

For a separate check around birth we hold the critical radius function $r_f(Z,Z)$ fixed. With $0.105<Z<0.260$ m and $|R-r_f|<0.48$ mm the last sampled line exits by return 132 at $t=-0.001$. At $+0.001$, $5.648\uw$ remains after 1024 returns, compared with $5.652\uw$ by direct integration.

\clearpage
\section{A separate finite-pressure test of island birth}
\subsection{Free-boundary equilibrium endpoints}
To check the creation of periodic orbits with plasma response, we use a separate four-period configuration with 40 coils, five current groups and a $4/4$ resonance. One return spans $2\pi$. The geometry, the fifth current and the sum of the other four currents are fixed. The signed coordinate $s$ measures projection along the local constrained direction in units of $54.060$ kA. In this example the linear projection retains $0.04635$ of the unconstrained response, giving a current-norm factor of $21.6$. The two transverse corrections are determined from the principal residues. We recompute the free boundary and bootstrap current for each trial at target volume-averaged $\beta=3.50\%$.

The calculation uses nested surfaces with radial, poloidal and toroidal orders $(10,10,8)$, linear pressure in normalized toroidal flux and a drift-kinetic bootstrap calculation with an ion-root radial electric field. The initial enclosed flux is $47.9883$ Wb. We trace exterior field lines in the coil field plus a virtual-casing surface-current reconstruction. The target residues at $s=0$ are $-0.01781577166$ and $0.03723608485$. The table reports the maximum absolute deviation from these targets for each saved equilibrium. The intermediate states have different correction errors.

\begin{center}
\begin{tabular}{rrrrrrr}
\toprule
$s$ & $\|\delta I\|$ (kA) & Max.\ error & Orbits & Width (mm) & $\Phi_i$ (mWb) & Retained (mWb)\\
\midrule
$+1$ &54.37&$2.30\times10^{-9}$&2& ---&0&0\\
$+0.5$ &27.22&$4.60\times10^{-6}$&6&0.408&0.126&0.126\\
0 &0&0&6&1.046&0.612&0.613\\
$-0.5$ &27.12&$5.88\times10^{-9}$&6&1.605&1.261&1.261\\
$-1$ &54.23&$3.37\times10^{-9}$&6&2.129&2.034&2.034\\
$-2$ &108.47&$6.11\times10^{-8}$&6&3.082&3.810&3.809\\
$-4$ &217.10&$1.12\times10^{-8}$&6&4.842&8.235&8.235\\
\bottomrule
\end{tabular}
\end{center}

The last column uses a $560\times320$ grid over $1.10\le Z\le1.80$ m and $|R-r_0(Z,Z)|\le4$ mm about the central field, discarding exits through 512 returns. At $s=+1,-1$ the two residue differences between endpoints are $4.16\times10^{-9}$ and $5.68\times10^{-9}$. Reconstructing the same equilibria with volume currents instead gives about $1.95\times10^{-5}$ and $3.52\times10^{-7}$. The additional island at $-1$ carries $1.058\mw$ in this reconstruction. Coil quadrature also differs. For $+1$ the local diagonal gap stays negative in the volume reconstruction. The robust conclusion here concerns the change of orbit count. Absolute flux and precise matching depend on reconstruction.

\subsection{Separating source changes from equilibrium changes}
In a distinct test we combine the perturbed coil field with the reference plasma field, or vice versa, at fixed laboratory positions. We use two perturbation directions chosen to suppress the linear coil contribution (C) or plasma contribution (P) to the fold displacement. Between opposite extremes of C the plasma change alone switches the count from two to six in both reconstructions. The coil change alone keeps the count fixed at two for volume currents and six for surface currents. Along P these roles interchange. Thus which source controls birth depends on direction. Mixed fields are diagnostics constructed from solved equilibria.

Finally, we interpolate the plasma field of two donors and correct the coil currents to enforce both principal residues. This path permits fine steps without assuming force balance between donors. Across 13 nodes the maximum residue residual is $1.51\times10^{-11}$ or less. With interpolation parameter $\tau$ and fold at $\tau_f=0.1263332$, the critical-line calculation gives $\Phi_i\sim2.34230(\tau-\tau_f)^{5/4}\,\mathrm{mWb}$. The four closest positive offsets give a slope of $1.25050$. This retrospective check is separate from the two vacuum predictions and from the equilibrium endpoints above.

\end{document}